\pdfoutput=1
\documentclass[conference,compsoc]{IEEEtran}

\usepackage{cite}
\usepackage{amsmath,amssymb,amsfonts}
\usepackage{algorithmic}
\usepackage{graphicx}
\usepackage{textcomp}
\usepackage{xcolor}
\usepackage{xspace}
\usepackage{booktabs}
\usepackage{tabularx}

\usepackage[hidelinks]{hyperref}
\usepackage[capitalise,nameinlink]{cleveref}

\def\BibTeX{{\rm B\kern-.05em{\sc i\kern-.025em b}\kern-.08em
    T\kern-.1667em\lower.7ex\hbox{E}\kern-.125emX}}

\usepackage[colorinlistoftodos,textsize=small]{todonotes}
\usepackage{longtable}
\usepackage{siunitx}
\usepackage{pgfplots}
\usetikzlibrary{arrows.meta,calc}
\definecolor{waitiaccent}{HTML}{EB6834}
\definecolor{waitiprimary}{HTML}{2A78D6}
\definecolor{waitiunclear}{HTML}{9A9890}
\definecolor{waiticontext}{HTML}{C9C7C0}
\definecolor{waitiink}{HTML}{0B0B0B}
\definecolor{waitimuted}{HTML}{52514E}
\definecolor{waitigridline}{HTML}{E6E5E1}
\pgfplotsset{
  compat=1.18,
  waiti/.style={
    width=\columnwidth, font=\footnotesize,
    axis line style={waitimuted, line width=0.4pt}, tick style={waitimuted, line width=0.4pt},
    tick label style={text=waitiink}, label style={text=waitiink},
    axis x line*=bottom, axis y line*=left, grid style={waitigridline, line width=0.4pt},
    every node near coord/.append style={text=waitiink, font=\scriptsize},
  },
}

\definecolor{myPurple}{RGB}{120,60,160}

\definecolor{myTeal}{RGB}{0,120,120}

\newcommand{\mypar}[1]{\smallskip\noindent\textbf{#1.}\xspace}

\usepackage{eso-pic}

\AddToHookNext{shipout/foreground}{%
  \put(\LenToUnit{0.5\paperwidth},\LenToUnit{-0.8in}){%
    \makebox[0pt]{\normalsize Accepted at the Workshop on AI for Cyber Threat Intelligence (WAITI 2026), co-located with ACSAC 2026}}%
  \put(\LenToUnit{0.5\paperwidth},\LenToUnit{-\paperheight+0.4in}){%
    \makebox[0pt][c]{\raisebox{0pt}[\height][0pt]{\fbox{\parbox{\dimexpr\textwidth-2\fboxsep-2\fboxrule\relax}{\footnotesize
      \textcopyright~2026 IEEE. Personal use of this material is permitted. Permission from IEEE must be obtained for all other uses, in any current or future media, including reprinting/republishing this material for advertising or promotional purposes, creating new collective works, for resale or redistribution to servers or lists, or reuse of any copyrighted component of this work in other works.}}}}}}
\begin{document}

\title{From Exploits to Guidelines: What LLMs Can and Cannot\\Automate in IoT Threat Intelligence}

\author{\IEEEauthorblockN{Philipp Normann, Carlotta Tagliaro, Martina Lindorfer, and Daniel Arp}
\IEEEauthorblockA{TU Wien, Vienna, Austria\\
\{philipp.normann, daniel.arp\}@tuwien.ac.at, \{carlotta, martina\}@seclab.wien}}

\maketitle

\begin{abstract}
IoT security guidelines aim to prevent exploitable vulnerabilities, and the EU Cyber Resilience Act will require products to reach the market without known exploitable vulnerabilities.
To our knowledge, no study has compared such guidance with vulnerabilities known to have been exploited in practice. We do so using the US CISA's KEV catalog and documented IoT attacks, and test what language models can and cannot automate.
Our language-model pipeline identifies flaw weaknesses from vulnerability reports and analyzes 24,698 recommendations from 180 IoT security guidelines, seven times as many guidelines as a prior manual study, for a few dollars.
Against human labels, it matches the exact CWE for 33 of 40 test flaws, versus 25 for KEV's first-listed CWE, extracts all 78 provisions of ETSI EN~303~645, and keeps an applicable provision in its retrieval pool for 55 of 56 rated flaws.
Injection and memory-safety flaws account for 130 of 204 KEV-listed IoT vulnerabilities, while weak or default credentials start 7 of 15 additional incident causes outside KEV.
Whether guidance specifically prevents a flaw, however, remains a human judgment that divides even the authors, who confirm the model's specific picks for 35 and 23 of 40 flaws.
In a separate sample, 36 of 80 recommendations name no weakness.
Rated by hand, EN~303~645 has an applicable provision for 57 of 58 exploited device flaws. For phone-platform and chip flaws, it has one for only 11 of 32, and none that addresses the flaw specifically.
\end{abstract}

\section{Introduction}
\label{sec:intro}

Internet of Things (IoT) systems are now deployed in homes, businesses, and critical infrastructure, and they increasingly depend on software running across devices, companion applications, and remote services; a weakness in any component can expose devices and users to attack. One common response has been to publish IoT cybersecurity guidelines that translate security knowledge into recommendations for designing, developing, deploying, and maintaining IoT systems over their lifetime.

Such guidance is also becoming more important from a regulatory perspective. In the European Union, the Cyber Resilience Act (CRA) requires manufacturers to report actively exploited vulnerabilities and to place products on the market without known exploitable vulnerabilities~\cite{eu2024cra}.
This raises the question of how existing guidelines relate to vulnerabilities known to have been exploited in practice.

Chen et al.~\cite{chen2024iotguidelines} systematically analyzed the contents and utility of IoT cybersecurity guidelines. They collected 142 guidelines and manually sampled 25 until saturation, extracting 958 unique recommendations.
Matching these to the design flaws of 97 IoT vulnerabilities from the Common Vulnerabilities and Exposures (CVE) list, they found that 21\% were not addressed by any guideline. The manual study sampled CVEs without regard to exploitation. Such comparisons do not scale by hand, so we ask what an LLM pipeline can automate and where human judgment is needed.

We extend Chen et al.'s study with an automated large language model (LLM) pipeline that links IoT vulnerabilities to security-guideline recommendations. We start from the Known Exploited Vulnerabilities (KEV) catalog of the US Cybersecurity and Infrastructure Security Agency (CISA)~\cite{cisaKEV}, which records vulnerabilities with evidence of exploitation, and identify 204 entries affecting IoT devices, platforms, and chips. We complement KEV with 15 causes from documented IoT attacks that are not represented by the KEV entries. For each flaw, we derive its root cause as one or more entries of MITRE's Common Weakness Enumeration (CWE)~\cite{mitrecwe} and the MITRE ATT\&CK technique by which the attacker reaches it~\cite{mitreattack}, using advisories and their linked reports rather than KEV's CWE labels alone.

We then compare these flaws against the recommendations of 180 IoT security guidelines. The pipeline extracts recommendations from the guidelines and, for each flaw and guideline layer, retrieves the most relevant recommendations. An LLM judges each candidate as a \emph{specific} countermeasure, a \emph{generic} recommendation, or unrelated. We also test whether the LLM can label each recommendation with the weakness (CWE) it names, using two authors' labels as reference. We evaluate each pipeline stage against human labels (\cref{fig:pipeline,fig:validation}). We also manually rate ETSI EN~303~645~\cite{etsi303645}, which lets us distinguish failures in candidate retrieval from errors in the coverage judgment itself and compare the standard with the exploited flaws. 

Our main findings and contributions are:
\begin{itemize}[\setlength{\IEEElabelindent}{0pt}\IEEEsetlabelwidth{\textbullet}]
    \item \textbf{We automate and scale up the comparison of exploited IoT vulnerabilities with security guidelines, and test each stage.}
    Our LLM pipeline analyzes 180 guidelines with 24,698 recommendations, seven times as many guidelines as Chen et al.'s manual study, for a few dollars in API costs. Extraction recovers 70 of 74 of Chen et al.'s manually extracted recommendations on held-out guidelines and all 78 provisions of EN~303~645. The IoT screen finds all 136 IoT entries among 1,152 held-out KEV entries (precision 0.87). By reading the reports behind KEV, the pipeline identifies the exact CWE agreed on by human analysts for 33 of 40 test flaws, compared with 25 for KEV's first-listed CWE. For 55 of the 56 flaws we rated, retrieval keeps an applicable EN~303~645 provision among its candidates.
    \item \textbf{We characterize the weaknesses in exploited IoT vulnerabilities.}
    Among the 204 KEV IoT vulnerabilities, injection and memory-safety flaws account for 130 cases (70 injections and 60 memory-safety bugs). Of the 130 device vulnerabilities, 117 are reached through network-facing services, while 46 of 74 phone-platform and chip vulnerabilities involve local privilege escalation. Weak or default credentials underlie only 3 of the 204 KEV entries but start 7 of the 15 additional incident causes.
    \item \textbf{We show that deciding whether guidance specifically prevents a flaw remains a human judgment.}
    Matching guidance to single flaws is consistent for relevance (38 of 40 flaws) but not for specificity: the authors confirm the judge's specific picks for 35 and 23 of 40 flaws. In a sample of 80 recommendations, 36 name no weakness, and the authors agree only moderately on the weakness category ($\kappa=0.67$); the classifier reaches $\kappa=0.54$ against the settled labels. Rated by hand, at least one EN~303~645 provision applies to 57 of 58 device flaws and specifically covers 25, but only 11 of 32 phone-platform and chip flaws have an applicable provision, and none is specifically covered.
    \item \textbf{We derive lessons for automating threat intelligence with LLMs.}
    Reading unstructured reports, the LLM improved on KEV's CWE labels, whereas for the ATT\&CK technique a CVSS rule nearly matched it (35 vs.\ 37 of 40). During development, reasoning improved comparisons across many candidates but not single-entry classification, and explicit definitions improved accuracy more than prompting techniques. Finally, LLM judges should be tested for their ability to abstain, for example with an explicit option for insufficient detail. Ours left only 9 of 204 flaws without a specific pick.
\end{itemize}

We release labeled vulnerabilities and incidents, their root causes, extracted recommendations, coverage labels, all LLM requests and responses, and the analysis pipeline.\footnote{\begin{tabular}[t]{@{}l@{\ }l@{}}GitHub: & \url{https://github.com/sailab-vienna/exploits-to-guidelines}\\Zenodo: & \url{https://doi.org/10.5281/zenodo.23773885}\end{tabular}}

\section{Data and Definitions}
\label{sec:data}

\mypar{Guidelines}
We study 180 IoT security guidelines in three layers. L1 contains the 25 guidelines analyzed by Chen et al., represented by their 958 recommendations. L2 contains 114 other guidelines from their 2022 collection (2,934 pages, 13,715 records). L3 contains 41 guidelines published since 2022 (2,186 pages, 10,025 records), including 23 new documents and 18 newer versions, among them EN~303~645.

\mypar{Exploited vulnerabilities}
To characterize security problems that are exploited in practice, we use CISA's KEV catalog~\cite{cisaKEV}. Our snapshot of 29 September 2026 contains 1,729 entries. We classify each as IoT, enterprise appliance (e.g., firewalls and VPN gateways), or other. We define IoT as networked devices with embedded firmware, together with their chips, SDKs, operating systems, and software made specifically to manage them. We include chips even when they primarily ship in phones, as well as Android and operating systems shared between phones, TVs, and watches.
One author classified the full KEV catalog by vendor and product. Another author independently classified the 576 entries flagged by a keyword list or an earlier version of our IoT screen, and then, blind, the 102 additional entries that the first labeler had classified as IoT ($\kappa=0.84$ for IoT versus the rest, where Cohen's $\kappa$ measures agreement beyond chance).
We resolved all disagreements together. The resulting dataset contains 204 IoT vulnerabilities: 130 affecting devices and 74 affecting phone platforms and chips, which we distinguish where their results differ.

\mypar{Incidents}
KEV contains vulnerabilities with CVE identifiers, and misses attacks that require no vulnerability, such as logging in with a default
password. To complement it, one author collected 28 publicly reported IoT attacks since 2023 and recorded, from their technical sources, how attackers gained access. Fifteen expose a cause that is not represented by their KEV vulnerabilities and enter our analysis as additional flaws. Because only one author labeled these incidents, we include them in the weakness and coverage analysis but not in measurements of labeling accuracy.

\mypar{Flaws and root causes}
A \emph{flaw} is one of the 204 IoT KEV entries or one of the 15 additional incident causes, for 219 flaws in total. We characterize each by its weakness and by how attackers exploit it. The weakness is one or more MITRE CWEs~\cite{mitrecwe}, grouped for analysis using the CWE-1400 weakness categories~\cite{mitrecwe1400}. When several weaknesses form an exploit chain, we record them in attack order. The ATT\&CK technique~\cite{mitreattack} describes how the attacker reaches the flaw. Following MITRE's methodology for relating vulnerabilities to ATT\&CK~\cite{ctid2023attackcve}, we choose it from a closed set of relevant techniques, such as Exploit Public-Facing Application (T1190), Default Accounts (T1078.001), User Execution (T1204), and Exploitation for Privilege Escalation (T1068). For a chain of weaknesses, the technique corresponds to the attacker's first way in.

\mypar{Coverage}
We say that a recommendation \emph{covers} a flaw if satisfying it would remove the flaw or make it unreachable. 
Coverage is \emph{specific} when a developer could not follow the recommendation as written and still ship the flaw; for example, ``do not hard-code passwords'' specifically covers a hard-coded password.
Coverage is \emph{generic} when the recommendation is relevant but can still be followed while the flaw remains; for example, ``validate all input'' for a particular command injection. 
Otherwise, coverage is \emph{none}. When the distinction between specific and generic is unclear, we choose generic.
We count only recommendations that prevent the flaw or prevent an attacker from reaching it. Advice that merely patches an already deployed flaw, detects exploitation, limits its consequences, or calls for security in general does not count. A recommendation \emph{applies} to a flaw if it covers it specifically or generically. The authors and the pipeline use the same written labeling rule.

\section{Pipeline}
\label{sec:pipeline}

\begin{figure}[t]
\centering
\begin{tikzpicture}[
  font=\footnotesize,
  text=waitiink,
  x=1mm,
  y=1mm,
  row/.style={
    anchor=north west,
    align=left,
    inner xsep=2.2mm,
    inner ysep=1.3mm,
    outer sep=0pt
  },
  llm/.style={},
  human/.style={},
  retrieval/.style={},
  cell/.style={
    anchor=north,
    align=center,
    execute at begin node={\hyphenpenalty=10000},
    inner xsep=0pt,
    inner ysep=1.3mm,
    outer sep=0pt
  },
  frame/.style={
    draw=waitimuted,
    line width=0.4pt
  },
  hair/.style={
    draw=waitimuted!40,
    line width=0.4pt
  },
  top/.style={
    draw=waitiink,
    line width=0.6pt
  },
  bottom/.style={
    draw=waitiink,
    line width=0.6pt
  },
  flow/.style={
    -{Latex[length=2.4pt,width=2.1pt]},
    line width=0.4pt,
    draw=waitimuted
  },
  label/.style={
    text=waitiink!80,
    inner sep=0.8pt
  }
]

\colorlet{waitisub}{waitiink!78}

\newcommand\step[2]{%
  \textbf{#1}\strut\\%
  {\color{waitisub}#2\strut}%
}

\newcommand\who[2]{%
  \draw[
    draw=#2,
    line width=1.4pt
  ]
  ([xshift=0.9pt,yshift=-0.2pt]#1.north west)
  --
  ([xshift=0.9pt,yshift=0.2pt]#1.south west);
}

\def\lane{40}
\def\gap{4}
\pgfmathsetmacro\rightx{\lane+\gap}
\pgfmathsetmacro\full{2*\lane+\gap}
\def\inner{\lane mm-4.4mm}

\node[cell, text width=\lane mm] (guidance) at (\lane/2,0)
  {180 IoT security guidelines\strut\\
   {\color{waitisub}155 read (5,120 pages),\\25 from Chen et al.\strut}};

\node[cell, text width=\lane mm] (threats)
  at (\rightx+\lane/2,0)
  {Exploited vulnerabilities\strut\\
   {\color{waitisub}1,729 in KEV,\\28 reported incidents\strut}};

\draw[top]
  (guidance.north west) -- (guidance.north east)
  (threats.north west) -- (threats.north east);

\node[row, llm, text width=\inner] (extract)
  at ($(guidance.south west)+(0,-3.2)$)
  {\step{Extraction}
  {recommendations with\\verified quotes}};

\node[row, llm, text width=\inner] (classify)
  at (extract.south west)
  {\step{Weakness labels}
  {the weakness (CWE) each\\names, or none}};

\node[row, human, text width=\inner] (guideeval)
  at (classify.south west)
  {\step{Guideline tests}
  {two authors label\\80 recommendations}};

\draw[frame]
  (extract.north west) rectangle (guideeval.south east);

\draw[hair]
  (extract.south west) -- (extract.south east)
  (classify.south west) -- (classify.south east);

\draw[flow]
  (guidance.south) -- (guidance.south |- extract.north);

\node[row, llm, text width=\inner] (screen)
  at ($(threats.south west)+(0,-3.2)$)
  {\step{IoT screen}
  {IoT or not, checked against the authors' classes}};

\node[row, llm, text width=\inner] (cause)
  at (screen.south west)
  {\step{Root cause}
  {weakness (CWE) and\\attack technique}};

\node[row, human, text width=\inner] (threateval)
  at (cause.south west)
  {\step{Root-cause test}
  {two authors label\\40 flaws blind}};

\draw[frame]
  (screen.north west) rectangle (threateval.south east);

\draw[hair]
  (screen.south west) -- (screen.south east)
  (cause.south west) -- (cause.south east);

\draw[flow]
  (threats.south) -- (threats.south |- screen.north);

\path let
  \p1=(guideeval.south),
  \p2=(threateval.south)
  in coordinate (low) at (0,{min(\y1,\y2)});

\path (low) ++(0,-7) coordinate (join);
\path (join) ++(0,-3) coordinate (meet);

\node[row, text width=\inner] (compare)
  at (meet)
  {\step{Per product type}
  {devices apart from phone platforms and chips}};

\node[row, human, text width=\inner] (rating)
  at (compare.south west)
  {\step{EN~303~645 rating}
  {the provisions that apply\\to 90 flaws, by hand}};

\node[row, retrieval, text width=\inner] (search)
  at (meet -| threateval.west)
  {\step{Per flaw: retrieval}
  {the 100 closest recommendations per flaw and layer}};

\node[row, llm, text width=\inner] (judge)
  at (search.south west)
  {\step{Coverage judgment}
  {the candidates that apply, specific or generic}};

\node[row, human, text width=\inner] (coverageeval)
  at (judge.south west)
  {\step{Coverage test}
  {two authors label three picks for 40 flaws, blind}};

\draw[frame]
  (compare.north west) rectangle (rating.south east)
  (search.north west) rectangle (coverageeval.south east);

\draw[hair]
  (compare.south west) -- (compare.south east)
  (search.south west) -- (search.south east)
  (judge.south west) -- (judge.south east);

\draw[draw=waitimuted, line width=0.4pt]
  (guideeval.south) -- (guideeval.south |- join)
  (threateval.south) -- (threateval.south |- join)
  (guideeval.south |- join) -- (threateval.south |- join);

\draw[flow]
  (guideeval.south |- join) -- (guideeval.south |- compare.north);

\draw[flow]
  (threateval.south |- join) -- (threateval.south |- search.north);

\node[label, anchor=west, align=left]
  at ($(guideeval.south)!0.5!(guideeval.south |- join)+(0.7,0)$)
  {24,698\\recommendations};

\node[label, anchor=west]
  at ($(threateval.south)!0.5!(threateval.south |- join)+(0.7,0)$)
  {219 flaws};

\path let
  \p1=(rating.south),
  \p2=(coverageeval.south)
  in coordinate (end) at (\full/2,{min(\y1,\y2)});

\node[cell, text width=\full mm] (result)
  at ($(end)+(0,-3.2)$)
  {Exploited weaknesses and the guidance that reaches them\strut\\
   {\color{waitisub}
   relevant guidance per flaw, and EN~303~645 by product type\strut}};

\draw[top]
  (result.north west) -- (result.north east);

\draw[bottom]
  (result.south west) -- (result.south east);

\draw[flow]
  (rating.south) -- (rating.south |- result.north);

\draw[flow]
  (coverageeval.south) -- (coverageeval.south |- result.north);

\foreach \n in {extract,classify,screen,cause,judge} {
  \who{\n}{waitiprimary}
}

\who{search}{waitimuted!70}

\foreach \n in {guideeval,threateval,rating,coverageeval} {
  \who{\n}{waitiaccent}
}

\end{tikzpicture}
\caption{From IoT security guidance and observed exploitation to their comparison per flaw and, for EN~303~645, per product type. Bars mark steps performed by a generative LLM (blue), local retrieval models (gray), or the authors (orange). Automated stages are checked against human labels.}
\label{fig:pipeline}
\end{figure}
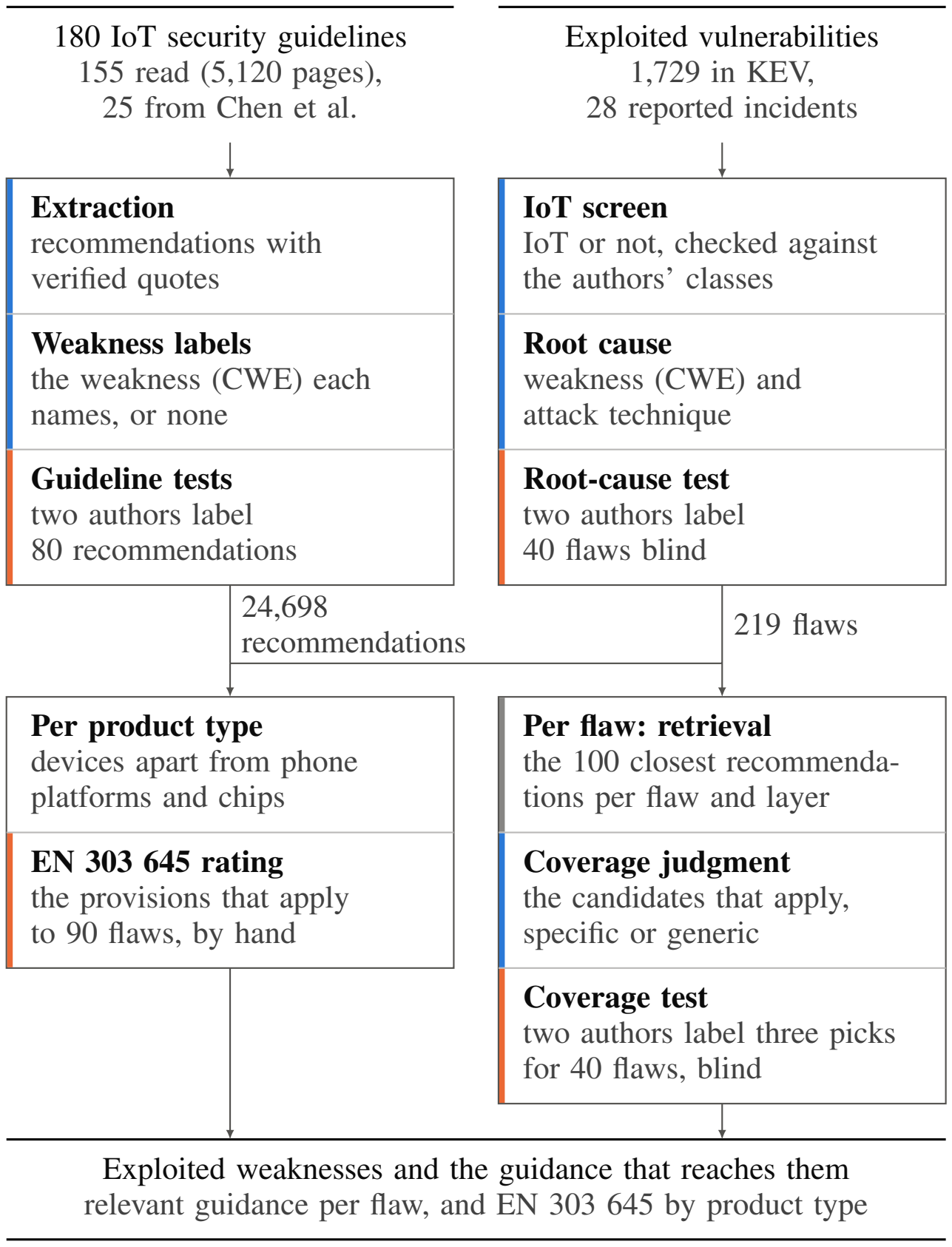

Exhaustively comparing 219 flaws with 24,698 recommendations is impractical. We automate large-scale reading, classification, and matching, and test each stage against human labels (\cref{fig:pipeline,fig:validation}). For reproducibility, all generative stages use the open-weight DeepSeek V4.1 Flash at temperature~0 through an API. Retrieval uses Qwen3 embedding and reranking models~\cite{qwen3embedding} on a local GPU.

\mypar{Recommendation extraction}
For the 155 documents of L2 and L3, the model reads all 5,120 guideline pages and extracts each recommendation together with a supporting quote; L1 enters as Chen et al.'s 958 published recommendations. We call each recommendation--quote pair a \emph{record}. A record is retained only if its quoted text occurs verbatim in the source page.

\mypar{Recommendation weaknesses}
The model labels a recommendation, without any flaw in view, with the most specific CWE its text names, normally one, or none: ``use parameterized queries'' and ``validate input to prevent SQL injection'' both name SQL injection (CWE-89), ``validate all input'' only improper input validation (CWE-20), and ``follow secure coding practices'' no weakness. These labels missed our bar (\cref{sec:validation}), so we do not use them to count the guidelines that cover each weakness class.

\mypar{IoT screen}
The model independently classifies every KEV entry using the same definitions and boundary rules as the authors. Our analysis uses the authors' settled IoT labels; we evaluate the automated screen as a way to apply the same classification to future KEV entries.

\mypar{Root cause}
For each IoT KEV entry, the model reads its KEV and NVD descriptions and up to two linked technical reports. It returns the supported CWE or CWE chain, the ATT\&CK technique, a one-sentence description of the mechanism, and a supporting quote. We verify the quote against the source text. For example, KEV describes CVE-2014-8361 in Realtek's SDK as improper input validation (CWE-20), whereas a linked technical report identifies an OS command injection (CWE-78) in a network-facing service (T1190). For the 15 incident causes, one author recorded the weakness and the technique from the technical sources of each incident.

\mypar{Candidate retrieval}
For each flaw and guideline layer, we use three complementary queries. Each retrieves 500 candidate recommendations with an embedding model, after which a reranker reorders the candidates and the three rankings are combined using reciprocal-rank fusion. The queries use (1) the flaw description and its CWE, (2) a restatement of what would have prevented the attacker from reaching the flaw, and (3) two requirement-style descriptions that the model generates from the flaw.

\mypar{Coverage judgment}
For each flaw and layer, the generative model reads the flaw and its top 100 candidates together in one prompt~\cite{zhuang2024setwise}. It returns every candidate that covers the flaw specifically, ordered by directness, and may additionally identify one generic recommendation. The judge also receives the CWE and mechanism produced by the root-cause stage; errors in that stage can propagate to coverage.

\section{Pipeline Validation}
\label{sec:validation}

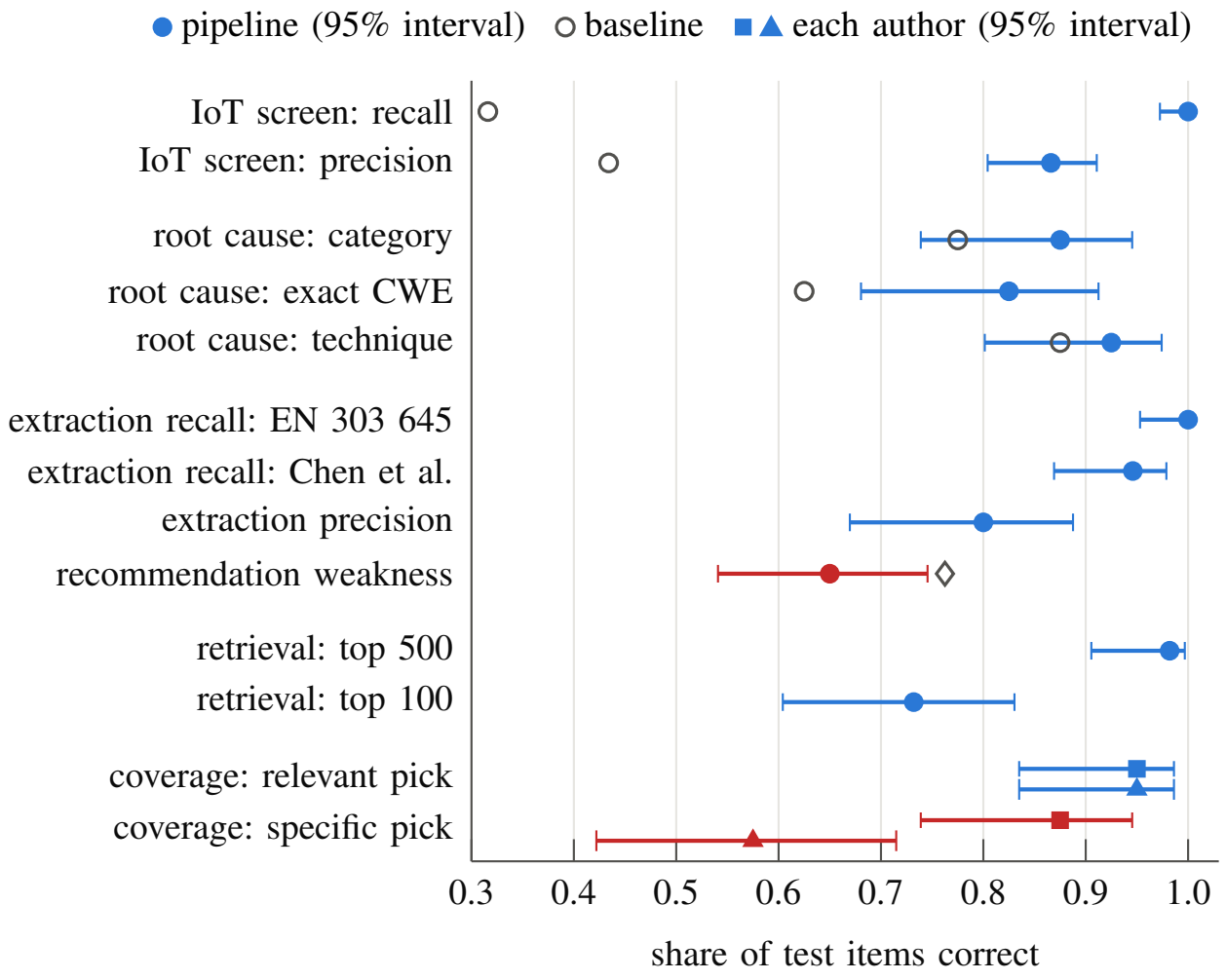
\begin{figure}[t]
\centering
\definecolor{waitishort}{HTML}{C62828}
\begin{tikzpicture}
\begin{axis}[
  waiti, scale only axis, width=\columnwidth-3.5cm, height=5.3cm,
  xmin=0.3, xmax=1.03, ymin=0.4, ymax=15.6, y dir=reverse,
  xtick={0.3,0.4,0.5,0.6,0.7,0.8,0.9,1.0}, xticklabels={0.3,0.4,0.5,0.6,0.7,0.8,0.9,1.0},
  xmajorgrids, xlabel={share of test items correct},
  ytick={1,2,3.5,4.5,5.5,7,8,9,10,11.5,12.5,14,15},
  yticklabels={IoT screen: recall, IoT screen: precision, root cause: category, root cause: exact CWE, root cause: technique,
               extraction recall: EN 303 645, extraction recall: Chen et al., extraction precision, recommendation weakness, retrieval: top 500, retrieval: top 100, coverage: relevant pick, coverage: specific pick},
  yticklabel style={font=\scriptsize}, xticklabel style={font=\scriptsize}, xlabel style={font=\scriptsize}, ytick style={draw=none},
  every axis plot/.append style={mark size=1.7pt},
  legend style={font=\scriptsize, draw=none, fill=none, at={(1,1.02)}, anchor=south east, legend columns=3, cells={anchor=west},
                /tikz/every even column/.append style={column sep=4pt}},
]
\addplot[only marks, mark=*, color=waitiprimary,
         error bars/.cd, x dir=both, x explicit, error bar style={line width=0.8pt, color=waitiprimary}]
coordinates {
  (1.000,1)   -= (0.0275,0) += (0,0)          %
  (0.866,2)   -= (0.0618,0) += (0.0448,0)     %
  (0.875,3.5) -= (0.1361,0) += (0.0704,0)     %
  (0.825,4.5) -= (0.1445,0) += (0.0875,0)     %
  (0.925,5.5) -= (0.1236,0) += (0.0492,0)     %
  (1.000,7)   -= (0.0469,0) += (0,0)          %
  (0.946,8)   -= (0.0769,0) += (0.0328,0)     %
  (0.800,9)   -= (0.1304,0) += (0.0876,0)     %
  (0.982,11.5) -= (0.0765,0) += (0.0148,0)    %
  (0.732,12.5) -= (0.1279,0) += (0.0984,0)    %
};
\addlegendentry{pipeline (95\% interval)}
\addplot[only marks, mark=o, color=waitimuted, mark options={line width=0.6pt}]
coordinates {
  (0.316,1)   %
  (0.434,2)   %
  (0.775,3.5) %
  (0.625,4.5) %
  (0.875,5.5) %
};
\addlegendentry{baseline}
\addplot[only marks, mark=*, color=waitishort, forget plot,
         error bars/.cd, x dir=both, x explicit, error bar style={line width=0.8pt, color=waitishort}]
coordinates {(0.650,10) -= (0.1092,0) += (0.0955,0)};   %
\addplot[only marks, mark=diamond, mark size=2.2pt, color=waitimuted, mark options={line width=0.6pt}, forget plot]
coordinates {(0.7625,10)};   %
\addplot[only marks, mark=square*, mark size=1.5pt, color=waitiprimary,
         legend image code/.code={\fill (0cm,-0.05cm) rectangle (0.1cm,0.05cm); \fill (0.17cm,-0.055cm) -- (0.31cm,-0.055cm) -- (0.24cm,0.07cm) -- cycle;},
         error bars/.cd, x dir=both, x explicit, error bar style={line width=0.8pt, color=waitiprimary}]
coordinates {
  (0.950,13.8) -= (0.1150,0) += (0.0362,0)    %
};
\addlegendentry{each author (95\% interval)}
\addplot[only marks, mark=triangle*, mark size=2pt, color=waitiprimary, forget plot,
         error bars/.cd, x dir=both, x explicit, error bar style={line width=0.8pt, color=waitiprimary}]
coordinates {
  (0.950,14.2) -= (0.1150,0) += (0.0362,0)    %
};
\addplot[only marks, mark=square*, mark size=1.5pt, color=waitishort, forget plot,
         error bars/.cd, x dir=both, x explicit, error bar style={line width=0.8pt, color=waitishort}]
coordinates {(0.875,14.8) -= (0.1361,0) += (0.0704,0)};   %
\addplot[only marks, mark=triangle*, mark size=2pt, color=waitishort, forget plot,
         error bars/.cd, x dir=both, x explicit, error bar style={line width=0.8pt, color=waitishort}]
coordinates {(0.575,15.2) -= (0.1530,0) += (0.1399,0)};   %
\end{axis}
\end{tikzpicture}
\caption{Pipeline stages evaluated against held-out human labels. Filled dots show the selected pipeline version with Wilson 95\% confidence intervals; hollow dots show the corresponding baseline where applicable: a keyword filter for the IoT screen, and KEV's first-listed CWE or a CVSS rule for the root cause. For coverage, the square and the triangle show the two authors, who agree on relevant picks but not on specific ones. Red marks the two steps that do not hold up. The authors disagree on specific picks, and the classifier stays below the bar set beforehand. The diamond shows the authors' agreement on recommendation weaknesses.}
\label{fig:validation}
\end{figure}

We evaluate every automated stage against human labels (\cref{fig:validation}). Before tuning, we split the available labeled data into development and test sets, with twice as many items in the test set. We select prompt, retrieval, and judging variants only on the development data, using decision rules fixed before each comparison. We then evaluate the selected version once on the held-out test set. Where a simpler method exists, we evaluate it on the same test items as a baseline: a keyword filter for the IoT screen, KEV's first-listed CWE for the weakness, and a rule derived from the CVSS vector for the technique. Labelers do not see the pipeline's answers while producing test labels.

\mypar{IoT screen}
We evaluate the IoT screen on 1,152 held-out KEV entries. It finds all 136 IoT entries, with precision 0.87, whereas a keyword filter built from the terms of ten IoT security surveys finds only 43, with precision 0.43.

\mypar{Root cause}
Two authors independently label 40 test flaws and then settle their
disagreements. They reach $\kappa=0.81$ on the weakness category and $0.87$ on the ATT\&CK technique. Our labeling rule asks for the most specific CWE supported by the technical sources.
The pipeline matches the settled exact CWE for 33 of 40 flaws, compared with 25 for KEV's first-listed CWE. In all eight cases where exactly one of the two is correct, it is the pipeline (exact McNemar test, $p=0.008$). For the ATT\&CK technique, by contrast, the LLM adds little: a rule that reads only the CVSS vector matches 35 of 40 labels, against the model's 37.

\mypar{Extraction}
We evaluate extraction for both recall and precision. For recall, an author maps each of EN~303~645's 78 provisions to the extracted records; every provision is represented by at least one record. As an external comparison, on four of Chen et al.'s guidelines held out from development, the extracted records match 70 of their 74 manually extracted recommendations. 
For precision, both authors independently label the same 50 randomly sampled L2/L3 records using our written codebook and then resolve disagreements. Of the 50 records, 43 (86\%) state a recommendation made by the source, however vague; 44 (88\%) faithfully preserve the quote's actor, object, condition, and normative force (\emph{shall} or \emph{should}) without adding any; and 40 (80\%) satisfy both criteria. The authors agree on 45/50 and 43/50 records, respectively ($\kappa=0.56$ and $0.41$); the modest $\kappa$ values reflect the strong class imbalance toward positive labels. A record that contains no actual recommendation can affect coverage only if the coverage judge also accepts it, which is measured separately by the coverage test.

\mypar{Retrieval}
Before seeing any retrieval results, an author manually rates which EN~303~645 provisions would prevent each of 75 test flaws (60 KEV entries and 15 incidents), either specifically or, where none is specific, generically. Fifty-six flaws have at least one applicable provision. For 41 of these 56, a record expressing an applicable provision reaches the judge's top 100. A matching record is among the three combined 500-record pools for 55 of 56. The main loss therefore occurs during ranking from these pools to the judge's 100 rather than during extraction.

\mypar{Coverage judgment}
The coverage test contains 40 KEV flaws, outside the development set, that the judge labels as specifically covered. For each flaw, the authors inspect three of the judge's first picks from the three layers, specific ones where it made them (109 of 120 picks). They label each candidate as specific, generic, or none without seeing the judge's labels or each other's.
A flaw is \emph{confirmed} when an author labels at least one candidate specific that the judge also labeled specific. Before test labeling, we set 32 of the 40 flaws as the bar for reporting the judge's coverage directly.
\Cref{sec:results-perflaw} reports the result.

\mypar{Recommendation weaknesses}
Both authors labeled 80 sampled recommendations independently, then settled. They agree on the weakness category for 61 of 80 ($\kappa=0.67$, against 0.81 on flaws). The classifier, with its prompt fixed beforehand, matches the settled category for 52 ($\kappa=0.54$), below our bar of 0.6. Of the 80, 36 name no weakness, for example advice on updates. These can still prevent a flaw but fit no class, so we judge guidance per flaw.

\mypar{Lessons from automation}
Two patterns stood out.
First, for tasks that classify one item at a time, better evidence and clearer rules mattered more than elaborate prompting.
Reading the linked reports improved CWE assignment over KEV's metadata, while a simple rule based on the CVSS vector nearly matched the LLM for ATT\&CK.
Asking the model to reason did not improve the IoT screen and reduced root-cause accuracy by 7 points at the weakness-category level and 12 points for exact CWE.
The largest gain for the IoT screen instead came from making the boundary rules explicit (+0.11 F1).
Second, reasoning helped when the model had to compare many alternatives.
The coverage judge reads 100 recommendations at once; on development data, reasoning increased the flaw--layer cases with a human-confirmed pick from 9/18 to 17/19.
Without it, the judge sometimes labeled nearly every candidate as specific.
Even with reasoning, however, it proposed a specific match for 195 of the 204 KEV flaws.
For such judging tasks, the ability to return no match needs to be evaluated explicitly.

\section{Results}
\label{sec:results}

\subsection{Weaknesses in Exploited IoT Vulnerabilities}
\label{sec:results-attacks}

\begin{figure}[t]
\centering
\pgfmathsetlengthmacro\waiticell{(\columnwidth-2.25cm-0.3cm)/5}
\begin{tikzpicture}[x=\waiticell, y=-0.42cm, font=\scriptsize]
\node[anchor=south, align=center, inner sep=1pt, text=waitiink] at (0.5,-0.1) {Public-\\facing app\\{\color{waitimuted}T1190}};
\node[anchor=south, align=center, inner sep=1pt, text=waitiink] at (1.5,-0.1) {Privilege\\escalation\\{\color{waitimuted}T1068}};
\node[anchor=south, align=center, inner sep=1pt, text=waitiink] at (2.5,-0.1) {User\\execution\\{\color{waitimuted}T1204}};
\node[anchor=south, align=center, inner sep=1pt, text=waitiink] at (3.5,-0.1) {Default\\accounts\\{\color{waitimuted}T1078.001}};
\node[anchor=south, align=center, inner sep=1pt, text=waitiink] at (4.5,-0.1) {Supply\\chain\\{\color{waitimuted}T1195}};
\node[anchor=east, text width=2.25cm, align=flush right, text=waitiink] at (-0.05,0.5) {Injection};
\fill[waitiprimary, opacity=0.93] (0,0) rectangle +(1,1);
\node[text=white] at (0.5,0.5) {65};
\node[text=waitiink] at (1.5,0.5) {};
\fill[waitiprimary, opacity=0.15] (2,0) rectangle +(1,1);
\node[text=waitiink] at (2.5,0.5) {5};
\node[text=waitiink] at (3.5,0.5) {};
\node[text=waitiink] at (4.5,0.5) {};
\node[anchor=east, text width=2.25cm, align=flush right, text=waitiink] at (-0.05,1.5) {Memory safety};
\fill[waitiprimary, opacity=0.26] (0,1) rectangle +(1,1);
\node[text=waitiink] at (0.5,1.5) {14};
\fill[waitiprimary, opacity=0.49] (1,1) rectangle +(1,1);
\node[text=waitiink] at (1.5,1.5) {31};
\fill[waitiprimary, opacity=0.28] (2,1) rectangle +(1,1);
\node[text=waitiink] at (2.5,1.5) {15};
\node[text=waitiink] at (3.5,1.5) {};
\node[text=waitiink] at (4.5,1.5) {};
\node[anchor=east, text width=2.25cm, align=flush right, text=waitiink] at (-0.05,2.5) {Access control};
\fill[waitiprimary, opacity=0.32] (0,2) rectangle +(1,1);
\node[text=waitiink] at (0.5,2.5) {18};
\fill[waitiprimary, opacity=0.13] (1,2) rectangle +(1,1);
\node[text=waitiink] at (1.5,2.5) {4};
\fill[waitiprimary, opacity=0.12] (2,2) rectangle +(1,1);
\node[text=waitiink] at (2.5,2.5) {3};
\fill[waitiprimary, opacity=0.11] (3,2) rectangle +(1,1);
\node[text=waitiink] at (3.5,2.5) {2};
\node[text=waitiink] at (4.5,2.5) {};
\node[anchor=east, text width=2.25cm, align=flush right, text=waitiink] at (-0.05,3.5) {File handling};
\fill[waitiprimary, opacity=0.24] (0,3) rectangle +(1,1);
\node[text=waitiink] at (0.5,3.5) {12};
\node[text=waitiink] at (1.5,3.5) {};
\node[text=waitiink] at (2.5,3.5) {};
\node[text=waitiink] at (3.5,3.5) {};
\node[text=waitiink] at (4.5,3.5) {};
\node[anchor=east, text width=2.25cm, align=flush right, text=waitiink] at (-0.05,4.5) {Calculation};
\node[text=waitiink] at (0.5,4.5) {};
\fill[waitiprimary, opacity=0.15] (1,4) rectangle +(1,1);
\node[text=waitiink] at (1.5,4.5) {5};
\fill[waitiprimary, opacity=0.12] (2,4) rectangle +(1,1);
\node[text=waitiink] at (2.5,4.5) {3};
\node[text=waitiink] at (3.5,4.5) {};
\node[text=waitiink] at (4.5,4.5) {};
\node[anchor=east, text width=2.25cm, align=flush right, text=waitiink] at (-0.05,5.5) {Resource lifecycle};
\fill[waitiprimary, opacity=0.11] (0,5) rectangle +(1,1);
\node[text=waitiink] at (0.5,5.5) {2};
\fill[waitiprimary, opacity=0.11] (1,5) rectangle +(1,1);
\node[text=waitiink] at (1.5,5.5) {2};
\fill[waitiprimary, opacity=0.11] (2,5) rectangle +(1,1);
\node[text=waitiink] at (2.5,5.5) {2};
\node[text=waitiink] at (3.5,5.5) {};
\node[text=waitiink] at (4.5,5.5) {};
\node[anchor=east, text width=2.25cm, align=flush right, text=waitiink] at (-0.05,6.5) {Concurrency};
\node[text=waitiink] at (0.5,6.5) {};
\fill[waitiprimary, opacity=0.12] (1,6) rectangle +(1,1);
\node[text=waitiink] at (1.5,6.5) {3};
\fill[waitiprimary, opacity=0.09] (2,6) rectangle +(1,1);
\node[text=waitiink] at (2.5,6.5) {1};
\node[text=waitiink] at (3.5,6.5) {};
\node[text=waitiink] at (4.5,6.5) {};
\node[anchor=east, text width=2.25cm, align=flush right, text=waitiink] at (-0.05,7.5) {Input validation};
\fill[waitiprimary, opacity=0.12] (0,7) rectangle +(1,1);
\node[text=waitiink] at (0.5,7.5) {3};
\node[text=waitiink] at (1.5,7.5) {};
\fill[waitiprimary, opacity=0.09] (2,7) rectangle +(1,1);
\node[text=waitiink] at (2.5,7.5) {1};
\node[text=waitiink] at (3.5,7.5) {};
\node[text=waitiink] at (4.5,7.5) {};
\node[anchor=east, text width=2.25cm, align=flush right, text=waitiink] at (-0.05,8.5) {Other};
\fill[waitiprimary, opacity=0.15] (0,8) rectangle +(1,1);
\node[text=waitiink] at (0.5,8.5) {5};
\fill[waitiprimary, opacity=0.12] (1,8) rectangle +(1,1);
\node[text=waitiink] at (1.5,8.5) {3};
\fill[waitiprimary, opacity=0.12] (2,8) rectangle +(1,1);
\node[text=waitiink] at (2.5,8.5) {3};
\fill[waitiprimary, opacity=0.09] (3,8) rectangle +(1,1);
\node[text=waitiink] at (3.5,8.5) {1};
\fill[waitiprimary, opacity=0.09] (4,8) rectangle +(1,1);
\node[text=waitiink] at (4.5,8.5) {1};
\draw[waitigridline, line width=0.4pt] (0,0) -- (0,9);
\draw[waitigridline, line width=0.4pt] (1,0) -- (1,9);
\draw[waitigridline, line width=0.4pt] (2,0) -- (2,9);
\draw[waitigridline, line width=0.4pt] (3,0) -- (3,9);
\draw[waitigridline, line width=0.4pt] (4,0) -- (4,9);
\draw[waitigridline, line width=0.4pt] (5,0) -- (5,9);
\draw[waitigridline, line width=0.4pt] (0,0) -- (5,0);
\draw[waitigridline, line width=0.4pt] (0,1) -- (5,1);
\draw[waitigridline, line width=0.4pt] (0,2) -- (5,2);
\draw[waitigridline, line width=0.4pt] (0,3) -- (5,3);
\draw[waitigridline, line width=0.4pt] (0,4) -- (5,4);
\draw[waitigridline, line width=0.4pt] (0,5) -- (5,5);
\draw[waitigridline, line width=0.4pt] (0,6) -- (5,6);
\draw[waitigridline, line width=0.4pt] (0,7) -- (5,7);
\draw[waitigridline, line width=0.4pt] (0,8) -- (5,8);
\draw[waitigridline, line width=0.4pt] (0,9) -- (5,9);
\end{tikzpicture}
\caption{Weakness category (MITRE's CWE-1400 view, smaller categories grouped under Other) and ATT\&CK technique for the 204 KEV-listed IoT vulnerabilities, based on the pipeline's root-cause labels.}
\label{fig:attacks}
\end{figure}

Most of the KEV-listed IoT vulnerabilities are network-reachable coding flaws (\cref{fig:attacks}).
Injection (70 of 204) and memory-safety bugs (60) together account for almost two-thirds of the entries, followed by access-control flaws (27).
For devices, 117 of 130 flaws are reachable through a network-facing service.
Phone-platform and chip flaws look different: 46 of 74 are local privilege-escalation flaws reached by code already running on the device.
Only 3 of the 204 KEV entries rely on default or hard-coded passwords, compared with 7 of the 15 additional incident causes that start with weak or default credentials.
EN~303~645 explicitly addresses these threats in provisions 5.1-1 and 5.4-3.
Such incidents may be absent from KEV because they require no vulnerability with a CVE, or because KEV records a different vulnerability as the exploited cause.
KEV also marks 42 of the 204 IoT entries (21\%) as possibly end of life, compared with 5\% of the remaining catalog.

\mypar{KEV's own CWE}
Our root-cause labels come from the technical reports rather than relying only on KEV's CWE field.
On the 40 test entries, KEV's listed CWE differs from the settled CWE in 15 cases.
Seven use a parent or ancestor (for example, CWE-77 instead of CWE-78) or a broad class such as \emph{improper input validation} (CWE-20), five identify a different weakness or category, and three provide no CWE.
Across all 204 entries, the difference is large enough to change the weakness category for 33 entries (16\%): 14 have no CWE in KEV, two use a category identifier, and 17 map to a different category than our root-cause label.

\subsection{Matching Guidance to Single Flaws}
\label{sec:results-perflaw}

We first asked whether each exploited flaw matched a guideline recommendation that names a specific countermeasure.
For 38 of the 40 test flaws, each author found at least one recommendation among the judge's picks that addresses the flaw.
The authors agree only moderately on whether a candidate is specific
($\kappa=0.40$). 
One author confirms a specific pick from the judge for 35 of the 40 flaws, while the other confirms one for 23.
The disagreement is almost entirely one-directional: in 37 of the 38 differing rows, the same author labels the candidate as specific and the other does not.
Eighteen of these rows come from only five broad recommendations, such as using memory-safe languages, that can rule out a flaw without naming a targeted countermeasure (\cref{tab:ambiguous}).
The disagreement lies mainly at the boundary between broad preventive advice and a specific countermeasure.
After settlement, 34 of these 37 rows are labeled generic or none.
Only one author's result reaches the pre-specified threshold of 32 confirmed flaws, and the difference between raters is too large for us to report a meaningful per-flaw coverage rate.
The judge labels 195 of the 204 KEV flaws as specifically covered, far more than the human evaluation supports, so we do not interpret this as a coverage estimate.
The judge left nine flaws without a specific pick, eight of them in phone platforms and chips.
Both authors agreed with all nine abstentions: for eight they found only generic guidance, while for one the underlying cause is not disclosed.
For some vulnerabilities, the public evidence names only a broad weakness, such as ``memory corruption, addressed with improved bounds checking.'' No recommendation can then be matched more specifically than that.
We therefore use per-flaw matching mainly to retrieve relevant guidance, and rate EN~303~645 by hand instead.

\subsection{EN~303~645 by Product Type}
\label{sec:results-coverage}

\begin{figure}[t]
\centering
\begin{tikzpicture}
\begin{axis}[waiti,
  xbar stacked, scale only axis, width=\columnwidth-2.8cm, clip=false, height=1.1cm, bar width=8pt,
  xmin=0, xmax=100, ymin=-0.6, ymax=1.6,
  axis y line*=none, ytick style={draw=none},
  ytick={0,1}, yticklabels={Phone platforms and chips (32), Devices (58)},
  y tick label style={font=\scriptsize, align=right, text width=1.9cm},
  xtick={0,25,50,75,100}, xticklabel={\pgfmathprintnumber{\tick}\%},
  x tick label style={font=\scriptsize},
  legend style={at={(0.5,1.04)}, anchor=south, legend columns=-1, draw=none,
    font=\scriptsize, /tikz/every even column/.append style={column sep=6pt}},
  legend image code/.code={\fill[#1] (0cm,-0.06cm) rectangle (0.22cm,0.12cm);},
  nodes near coords,
  point meta=explicit symbolic,
  every node near coord/.append style={font=\scriptsize, text=white},
]
\addplot+[draw=none, fill=waitiprimary] coordinates
  {(0,0) [] (43.1,1) [25]};
\addplot+[draw=none, fill=waiticontext,
  every node near coord/.append style={text=waitiink}] coordinates
  {(34.4,0) [11] (55.2,1) [32]};
\addplot+[draw=none, fill=waitiaccent] coordinates
  {(65.6,0) [21] (1.7,1) []};
\node[font=\scriptsize, text=waitiink, anchor=west, inner sep=2pt] at (axis cs:100,1) {1};
\legend{Specific, Generic only, None}
\end{axis}
\end{tikzpicture}
\caption{EN~303~645 provisions for 90 KEV flaws, rated by hand with one author per flaw (bar labels are flaw counts). Each flaw counts once, as specific if any provision covers it specifically, otherwise as generic only or none. Ratings of specific are the least reliable (\cref{sec:results-perflaw}). \Cref{tab:en303645-categories} breaks the flaws down by weakness category.}
\label{fig:en303645}
\end{figure}
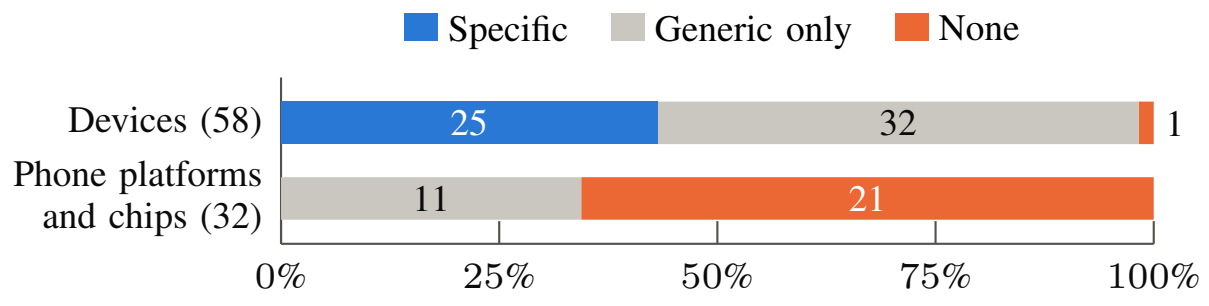

As a concrete case study, two authors assessed 90 KEV flaws against ETSI EN~303~645, the European baseline standard for consumer IoT security, with one author per flaw and the same coverage rule as above (\cref{fig:en303645}).
For device flaws, we rated a provision specific for 25 of 58 and applicable for 57 (98\%), including all 26 injection flaws.
The exception is a flaw in Arm's Trusted Firmware, which is closer to the chip level.
The most common match, for 29 device flaws, is provision 5.13-1B: ``Data input at application layer to the device via network interfaces shall be validated by the device regarding unexpected data input to prevent system manipulations and failures.''
The picture is different for phone platforms and chips.
For phone-platform and chip flaws, we rated no provision specific, and for 21 of 32 we identified no applicable EN~303~645 provision under our rule. Twelve of these are memory-safety bugs reached by code already running on the device (examples in \cref{tab:en-none}).

\section{Discussion}
\label{sec:discussion}

\mypar{For IoT security standards}
Under our rule, EN~303~645 has an applicable provision for nearly every rated device flaw in KEV. For most rated phone-platform and chip flaws, typically memory-safety bugs exploited for local privilege escalation, we identified no applicable provision. This is a scope mismatch more than a failure of the standard, which targets consumer devices, whereas the Cyber Resilience Act lists operating systems and microprocessors with security-related functionalities among its important products~\cite{eu2024cra}.

\mypar{Why specificity resists automation}
Both negative results are partly explained by how guidelines are written, as the examples in Appendix~\ref{app:ambiguous} show. Many recommendations state a goal or principle without naming a weakness (36 of 80 sampled), bundle several measures, or plausibly map to more than one CWE. The classifier failed on the same cases and also assigned weaknesses to process advice. Explicitly naming the weakness a recommendation targets could make such coverage judgments more reproducible.

\mypar{Implications for IoT threat intelligence}
Our results show that KEV's CWE labels alone can be too coarse for mapping flaws to defenses (\cref{sec:results-attacks}). In our test, reading the NVD record and linked technical reports reduced exact-CWE errors from 15 to 7 of 40.
At current API prices, root-cause analysis of the 204 IoT entries cost \$0.08, extracting 5,120 guideline pages \$1.50, and judging coverage for all 219 flaws in three layers \$3.11.

\mypar{Limitations}
First, KEV is US-centric, incomplete, and limited to vulnerabilities with CVEs~\cite{nistcswp41,vulncheck2026}.
Our incident sample captures some missing attack paths but is manually collected and non-representative. Also, KEV records exploitation but not its frequency, so our counts describe vulnerabilities, not attacks~\cite{alalsadi2023bin,alrawi2021circle}.
Second, we evaluate what guidelines say, not how manufacturers implement them; flaws with no applicable provision may still be prevented by other practices.
Third, some tests are small and exploratory, and each EN~303~645 flaw was rated by one author, although both authors' subsets show the same device-versus-platform contrast.
Both authors also knew that the judge had labeled every coverage-test flaw specifically covered, which may have biased them toward confirmation.
Finally, we test only DeepSeek V4.1 Flash, which may have seen KEV entries or guideline text during training.
It correctly labels both test flaws KEV added after the model's release, but two are too few for a test.
The human labels are unaffected.

\mypar{Ethics}
We use only public vulnerability advisories already listed in CISA's KEV catalog and public reports of security incidents.
The authors are the only human participants.

\section{Related Work}
\label{sec:related-work}

\mypar{IoT security guidelines}
IoT security standards and guidelines are fragmented~\cite {brass2018standardising}. Momenzadeh et al.~\cite{momenzadeh2020best} studied vulnerabilities in two IoT hubs and showed how existing best practices could have prevented them, while Pütz et al.~\cite{puetz2023acsac} translated best practices into test cases and evaluated their effectiveness on nine IoT products. Barrera et al.~\cite{barrera2023security} found that 68\% of 1,013 IoT security advice items do not meet their definition of an actionable practice, and Bellman and van Oorschot~\cite{bellman2023systematic} systematically compared the UK DCMS guidelines with the ETSI provisions that followed them. Most closely related, Chen et al.~\cite{chen2024iotguidelines} derived 958 recommendations from IoT guidelines, manually matched them to 97 CVEs sampled without regard to exploitation, and reported security failures, finding that 21\% of their CVEs remained unaddressed. We extend their analysis to a larger and newer guideline corpus and test it against vulnerabilities with evidence of exploitation.

\mypar{Exploited IoT vulnerabilities}
Prior work has studied which weaknesses attackers target in deployed IoT systems. Al Alsadi et al.\ found that IoT malware continues to exploit old vulnerabilities~\cite{alalsadi2022spring}; in a later study, 78\% of 11,893 malware binaries scanned for weak authentication rather than targeting a specific vulnerability~\cite{alalsadi2023bin}. We complement such measurements with KEV and documented incidents, and ask a different question: how contemporary IoT security guidance relates to the exploited flaws.

\mypar{Automated threat intelligence analysis}
LLMs have recently been used to classify IoT CVEs at scale~\cite{rezaei2026sok}, map CVEs to ATT\&CK techniques~\cite{triage2025}, and assign CWEs~\cite{simonetto2026cwe}. At the same time, systematizing automated TTP extraction from threat reports reveals substantial limitations~\cite{buechel2025sok}, and threat group profiles in public CTI knowledge bases often lack specificity~\cite{saha2026kitten}. Our pipeline goes beyond CVE descriptions by reading linked technical reports, and beyond vulnerability classification by extracting guideline recommendations, labeling their weaknesses, and judging which apply to each flaw.

\section{Conclusion}
\label{sec:conclusion}

Our LLM pipeline compares weaknesses in exploited IoT vulnerabilities with 180 IoT guidelines and their 24,698 recommendations, where prior work compared 25 guidelines by hand. At current API prices, it costs a few dollars, and each automated step is tested against human labels.
Reading the reports behind KEV improved exact-CWE assignment over KEV's own labels. Injection and memory-safety bugs dominate the KEV-listed IoT vulnerabilities, while weak or default credentials are much more common in our additional incident sample.
Matching guidance was consistent for relevance, but whether a recommendation specifically prevents a flaw divided even the authors, and the LLM judge rarely abstained. Rated by hand, EN~303~645 has an applicable provision for nearly every device flaw we assessed, but none for most phone-platform and chip flaws.
The pipeline is inexpensive to repeat as KEV and IoT guidance evolve, and it exposes the judgments that still resist automation.

\section*{Acknowledgments}
This work was supported by the Vienna Science and Technology Fund (WWTF) and the City of Vienna under projects BREADS [10.47379/VRG23011] and IoTIO [10.47379/ICT19056], the Austrian Science Fund (FWF) [10.55776/F8515-N], and netidee (Internet Stiftung Austria).

\section*{LLM Usage Statement}
LLMs are part of our method (\cref{sec:pipeline}), and we test each step against human labels; no LLM output became a label.
An LLM helped compile the first list of incidents, which an author checked against their sources, and suggested corrections when we checked our labels against the labeling guide; the authors decided on each.
LLMs also helped write the code of the pipeline, which the authors reviewed.
LLMs were used for editorial purposes in this manuscript, and all outputs were inspected by the authors to ensure accuracy and originality.

\bibliographystyle{IEEEtran}
\bibliography{references}

\appendices
\section{Examples}
\label{app:ambiguous}

\begin{table*}[!h]
\centering
\caption{Examples of recommendations the two authors labeled differently before settling. \textnormal{The first four ask which weakness a recommendation names (from 80 test recommendations), the last four whether it covers an exploited flaw specifically (from the coverage test of 40 flaws).}}
\label{tab:ambiguous}
\footnotesize
\begin{tabularx}{\textwidth}{@{}>{\raggedright\arraybackslash}X>{\raggedright\arraybackslash}p{3.1cm}>{\raggedright\arraybackslash}p{2.3cm}>{\raggedright\arraybackslash}p{2.3cm}>{\raggedright\arraybackslash}p{3.6cm}@{}}
\toprule
Recommendation & Question & Author A & Author B & Both readings fit, since \\
\midrule
``Establish clear trust boundaries based on your threat model and enforce access controls on all access outside those boundaries.'' & weakness named & CWE-284 Improper Access Control & CWE-653 Improper Isolation or Compartmentalization & it asks for both the boundaries and their enforcement \\
``The device should use an authenticated boot mechanism provided by the CPU.'' & weakness named & CWE-345 Insufficient Verification of Data Authenticity & CWE-1326 Missing Immutable Root of Trust in Hardware & a general and a hardware weakness both fit \\
``Use updated software for all components so that older security vulnerabilities are fixed.'' & weakness named & none & CWE-1395 Dependency on Vulnerable Third-Party Component & it reads as a goal or as a weakness to avoid \\
``Every debug interface must be disabled or protected via a best practice authentication or access control mechanism.'' & weakness named & CWE-284 Improper Access Control, CWE-1125 Excessive Attack Surface & CWE-1191 On-Chip Debug and Test Interface With Improper Access Control & it lists several measures, or names one hardware weakness \\
\midrule
``Memory-safe languages should be used.'' & use after free (Qualcomm chipsets, CVE-2025-27038) & specific & generic & it rules the flaw out, but as a general practice \\
``Keep un-trusted data separate from commands and queries to prevent injection.'' & command injection (Zyxel router, CVE-2017-6884) & specific & generic & it names the weakness but not how to avoid it \\
``Prevent external access to the IoT device management interface.'' & authentication bypass (ASUS routers, CVE-2021-32030) & specific & generic & it makes the flaw unreachable but leaves it in place \\
``Check for `dot-dot-slash' (../ or ..) path alteration characters.'' & path traversal (QNAP Photo Station, CVE-2019-7194) & specific & generic & it targets this flaw, but such a filter can be bypassed \\
\bottomrule
\end{tabularx}
\end{table*}

\begin{table*}[!h]
\centering
\caption{Examples of exploited flaws for which we identified no applicable EN~303~645 provision.}
\label{tab:en-none}
\footnotesize
\begin{tabularx}{\textwidth}{@{}>{\raggedright\arraybackslash}p{4.2cm}>{\raggedright\arraybackslash}X>{\raggedright\arraybackslash}p{6.2cm}@{}}
\toprule
Flaw & KEV description & Why no provision applies, in our reading \\
\midrule
Arm Mali GPU kernel driver, CVE-2022-38181 & a use after free that ``may allow a non-privileged user to gain root privilege'' & the bug lies in a driver and is exploited by code already on the device, while provision 5.13-1B covers data arriving via network interfaces \\
Qualcomm chipsets, CVE-2022-22071 & a use after free ``when process shell memory is freed using IOCTL munmap'' & the same, reached through a local kernel interface \\
Apple iOS, macOS, watchOS, CVE-2021-31010 & ``a sandboxed process may be able to circumvent sandbox restrictions'' & isolating applications on a general-purpose operating system lies outside the standard's focus on devices \\
Android Framework, CVE-2025-48572 & an ``unspecified vulnerability that allows for privilege escalation'' & the public evidence names no cause to match a provision against \\
\bottomrule
\end{tabularx}
\end{table*}

\Cref{tab:ambiguous} shows examples of recommendations on which the two authors, labeling independently, disagreed. In each case, both readings follow the written rule.

\Cref{tab:en-none} shows phone-platform and chip flaws for which we identified no applicable EN~303~645 provision, with our reading of why no provision applies.
\Cref{tab:en303645-categories} gives the EN~303~645 rating by product type and weakness category.

\begin{table}[h]
\centering
\caption{EN~303~645 rating of 90 KEV flaws by product type and weakness category. \textnormal{One author rated each flaw. A flaw's weakness category comes from its root-cause CWE, which the authors labeled for 60 flaws and the pipeline for the other 30.}}
\label{tab:en303645-categories}
\footnotesize
\setlength{\tabcolsep}{7pt}
\begin{tabular}{@{}lrr@{}}
\toprule
Flaws & Rated & None identified \\
\midrule
Devices & 58 & 1 \\
\quad injection & 26 & 0 \\
\quad access control & 14 & 0 \\
\quad memory safety & 7 & 1 \\
\quad other & 11 & 0 \\
\addlinespace
Phone platforms and chips & 32 & 21 \\
\quad memory safety & 19 & 12 \\
\quad other & 13 & 9 \\
\midrule
All & 90 & 22 \\
\bottomrule
\end{tabular}
\end{table}

\end{document}